\documentclass[aps,prd,twocolumn,showpacs,amsmath,amssymb]{revtex4-1}
\usepackage{amsmath} \usepackage{graphicx} \usepackage{subfigure}
\usepackage{epstopdf} \usepackage{color} \usepackage{multirow}
\usepackage{setspace} \usepackage{overpic} \usepackage{amssymb} 
\usepackage{ulem}
\usepackage{float}
\usepackage[bookmarksnumbered, pdfstartview=FitH,colorlinks,urlcolor=blue, citecolor=blue,linkcolor=blue] {hyperref}
\usepackage{lineno}
\usepackage{bm}
\usepackage{rotating}
\usepackage{xcolor}
\usepackage{makecell}
\usepackage{mathtext}
\usepackage{mathrsfs}
\usepackage[utf8]{inputenc}

\newcommand{\BESIIIorcid}[1]{\href{https://orcid.org/#1}{\hspace*{0.1em}\raisebox{-0.45ex}{\includegraphics[width=1em]{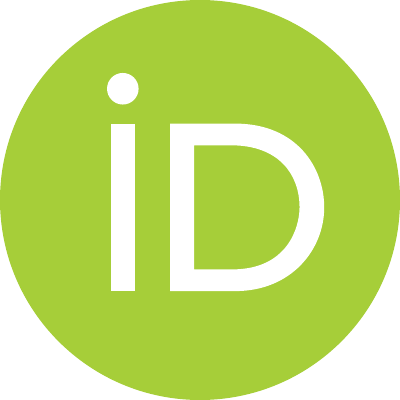}}}}

\let\oldequation\equation
\let\oldendequation\endequation
\renewenvironment{equation}
 {\linenomathNonumbers\oldequation}
 {\oldendequation\endlinenomath}

\newcommand{\too}{\rightarrow}
\newcommand{\Br}{\mathcal{B}}

\newcommand{\pip}{\pi^+}
\newcommand{\pim}{\pi^-}

\newcommand{\Kp}{K^+}
\newcommand{\Km}{K^-}

\newcommand{\Ks}{K^0_S}

\newcommand{\pb}{\bar{p}}
\newcommand{\pp}{\pi^+\pi^-}

\newcommand{\mL}{\mathcal{L}}

\newcommand{\nb}{\bar{n}}

\newcommand{\psipn}{\psi(3686)}

\newcommand{\jpsi}{J/\psi}

\newcommand{\Kstar}{K^{*}}

\newcommand{\Kstarpm}{K^{*\pm}}
\newcommand{\Lam}{\Lambda}

\newcommand{\Xim}{\Xi^{-}}

\begin{document}


\title{\boldmath Observation of $\psipn \too\nb\Kp\Ks\Xim+c.c.$}

\author{
\begin{small}
\begin{center}
M.~Ablikim$^{1}$\BESIIIorcid{0000-0002-3935-619X},
M.~N.~Achasov$^{4,c}$\BESIIIorcid{0000-0002-9400-8622},
P.~Adlarson$^{85}$\BESIIIorcid{0000-0001-6280-3851},
X.~C.~Ai$^{91}$\BESIIIorcid{0000-0003-3856-2415},
C.~S.~Akondi$^{32A,32B}$\BESIIIorcid{0000-0001-6303-5217},
R.~Aliberti$^{40}$\BESIIIorcid{0000-0003-3500-4012},
A.~Amoroso$^{84A,84C}$\BESIIIorcid{0000-0002-3095-8610},
Q.~An$^{80,67,\dagger}$,
M.~S.~Anderson$^{40}$\BESIIIorcid{0009-0008-1550-2632},
Y.~Bai$^{65}$\BESIIIorcid{0000-0001-6593-5665}
% ...
\\
\vspace{0.2cm}
(BESIII Collaboration)\\
\vspace{0.2cm} {\it
$^{1}$ Institute of High Energy Physics, Beijing 100049, People's Republic of China\\
% ...
$^{4}$ Budker Institute of Nuclear Physics SB RAS (BINP), Novosibirsk 630090, Russia\\
% ...
$^{32}$ INFN Sezione di Ferrara, (A)INFN Sezione di Ferrara, I-44122, Ferrara, Italy; (B)University of Ferrara, I-44122, Ferrara, Italy\\
% ...
$^{40}$ Johannes Gutenberg University of Mainz, Johann-Joachim-Becher-Weg 45, D-55099 Mainz, Germany\\
% ...
$^{65}$ Southeast University, Nanjing 211100, People's Republic of China\\
% ...
$^{67}$ State Key Laboratory of Particle Detection and Electronics, Beijing 100049, Hefei 230026, People's Republic of China\\
% ...
$^{80}$ University of Science and Technology of China, Hefei 230026, People's Republic of China\\
% ...
$^{84}$ University of Turin and INFN, (A)University of Turin, I-10125, Turin, Italy; (B)University of Eastern Piedmont, I-15121, Alessandria, Italy; (C)INFN, I-10125, Turin, Italy\\
$^{85}$ Uppsala University, Box 516, SE-75120 Uppsala, Sweden\\
% ...
$^{91}$ Zhengzhou University, Zhengzhou 450001, People's Republic of China\\
\vspace{0.2cm}
$^{\dagger}$ Deceased\\
% ...
$^{c}$ Also at the Novosibirsk State University, Novosibirsk, 630090, Russia\\
% ...
}
\end{center}
\vspace{0.4cm}
\end{small}
}

\date{\today}

\begin{abstract}
 Using a sample of $(2712.4 \pm 14.3) \times 10^6$ $\psipn$ events collected with the BESIII detector operating at the BEPCII collider, the decay $\psipn\too \nb\Kp\Ks\Xim+c.c.$ is observed for the first time with a significance of $10.3\sigma$, including systematic uncertainties. The corresponding branching fraction is measured to be $\Br(\psipn\too\nb\Kp\Ks\Xim+c.c.)=(2.05 \pm 0.31_{\text{stat}} \pm 0.20_{\text{syst}})\times 10^{-6}$, where the first uncertainty is statistical and the second systematic. No significant intermediate state is observed.
\end{abstract}

\maketitle

\section{Introduction}
Searches for exotic hadrons and excited baryons are of great interest, as they provide important tests of quantum chromodynamics (QCD)~\cite{Klempt:2009pi}. Considerable experimental effort has therefore been devoted to baryon spectroscopy, which plays a crucial role in understanding the nonperturbative dynamics of QCD. Despite significant progress, the current knowledge of excited baryon states remains incomplete, and many resonances predicted by the SU(3) flavor-symmetry multiplets have yet to be established experimentally.

Charmonium decays provide a clean, well-defined initial state and offer a useful laboratory for baryon spectroscopy and for studies of strange-hadron production. Although many baryonic decays of the $\psi(3686)$ and $J/\psi$ have been measured~\cite{pdg2026}, modes containing $\Xi$ hyperons and multiple strange hadrons remain relatively unexplored experimentally. Measurements of such rare multi-strange charmonium decays are therefore important for understanding the production mechanisms of strange baryons. Recently, the decays $\psipn\to\Lambda(1520)(\to pK^-)K^-\bar{\Xi}^{+}+c.c.$~\cite{Lam1520} and $\psipn\to pK^-\Ks\bar{\Xi}^{0}+c.c.$~\cite{BAM969} have been studied at BESIII, with branching fractions (BFs) at the $10^{-7}$ and $10^{-6}$ levels, respectively. A search for the charge-symmetry-related process $\psipn\to\nb\Kp\Ks\Xim+c.c.$ is thus well motivated, as it provides a test of isospin symmetry. The $\psipn$ data sample~\cite{psip_events} collected with the BESIII detector~\cite{Ablikim:2009aa} offers a good opportunity to study $\Xi$ hyperons and rare multi-strange hadronic final states.

In this work, we report the first observation and BF measurement of the decay $\psipn\to\nb\Kp\Ks\Xim+c.c.$, based on $(2712.4\pm14.3)\times10^6$ $\psipn$ events~\cite{psip_events} collected with the BESIII detector at a center-of-mass energy of $\sqrt{s}=3.686$~GeV in 2009, 2012, and 2021. Charge-conjugate modes are implied throughout this paper unless otherwise stated. 
Possible intermediate states in this decay are also investigated.

\section{BESIII DETECTOR AND MONTE CARLO SIMULATION}
\label{sec:BES}

The BESIII detector~\cite{Ablikim:2009aa} records $e^+ e^-$ collisions provided by the BEPCII collider~\cite{CXYu_bes3}. The cylindrical core of the BESIII detector covers 93\% of the full solid angle and consists of a helium-based multilayer drift chamber (MDC), a time-of-flight system (TOF), and a CsI(Tl) electromagnetic calorimeter (EMC), which are all enclosed in a superconducting solenoidal magnet providing a 1.0~T magnetic field. The solenoid is supported by an octagonal flux-return yoke with resistive plate muon identification modules interleaved with steel. The charged-particle momentum resolution at 1~GeV/$c$ is 0.5\%, and the $dE/dx$ resolution is 6\% for the electrons from Bhabha scattering. The EMC measures photon energies with a resolution of 2.5\% (5\%) at 1~GeV in the barrel (end-cap) region. The time resolution in the plastic scintillator TOF barrel region is 68~ps, while that in the end-cap region was 110~ps. The end-cap TOF system was upgraded in 2015 using multi-gap resistive plate chamber technology, providing a time resolution of 60~ps, which benefits $\sim83\%$ of the data used in this analysis~\cite{tof_a,tof_b,tof_c}.

Monte Carlo (MC) samples produced with a {\sc geant4}-based~\cite{geant4} software package, which includes the geometric description~\cite{detvis} of the BESIII detector and the detector response, are used to determine detection efficiencies and to estimate backgrounds. The simulation models the beam energy spread and initial-state radiation in the $e^+e^-$ annihilation using the generator {\sc kkmc}~\cite{kkmc_a,kkmc_b}. The inclusive MC sample includes the production of the $\psi(3686)$ resonance, the ISR production of the $J/\psi$, and the continuum processes incorporated in {\sc kkmc}. Particle decays are generated by {\sc evtgen}~\cite{evtgen_a,evtgen_b} for the known decay modes with BFs taken from the Particle Data Group (PDG)~\cite{pdg2026} and by {\sc lundcharm}~\cite{lundcharm_a,lundcharm_b} for the unknown ones. Final-state radiation from charged final-state particles is included using the {\sc photos} package~\cite{photos}. 

To determine the detection efficiency, the signal decay $\psipn\too \nb\Kp\Ks\Xim$ and the subsequent processes are all simulated with the phase-space (PHSP) generator model, where events are uniformly distributed in the PHSP.

\section{EVENT SELECTION}
\label{sec:selection}

The decay chain of interest is $\psipn\too \nb\Kp\Ks\Xim$, with $\Ks\too\pp$, $\Xim\too\Lam\pim$, and $\Lam\too p\pim$. A partial-reconstruction strategy is adopted, in which only the $\Xi^-$, $K^+$, and $K_S^0$ candidates are explicitly reconstructed and the $\bar{n}$ is inferred from its recoil four-momentum.

Charged tracks detected in the MDC are required to be within a polar angle ($\theta$) range of $|\rm{cos\theta}|<0.93$, where $\theta$ is defined with respect to the $z$-axis, the symmetry axis of the MDC. 
The distance of closest approach to the interaction point (IP) along the $z$-axis, $|V_z|$, is required to be less than 20~cm, while no requirement is imposed on the distance in the transverse plane, $|V_{xy}|$.
Charged kaon candidates are further required to satisfy $|V_{z}| < 10$~cm and $|V_{xy}| < 1$~cm. 
Particle identification~(PID) for charged tracks combines the ionization energy loss in the MDC~($dE/dx$) with the flight time measured by the TOF to form a likelihood $\mathcal{L}(h)~(h=p, K, \pi)$ for each particle hypothesis $h$.
Each track is assigned the particle type with the highest likelihood; for example, a track satisfying $\mL(p)>\mL(K)$ and $\mL(p)>\mL(\pi)$ is identified as a proton. Each event is required to contain at least one $p$, one $\pip$, three $\pim$, and exactly one $\Kp$ candidate.

The $\Lam$ candidates are reconstructed from $p\pim$ pairs using a vertex fit~\cite{vtx}, requiring the fitted decay length to be positive. The $\Lambda$ signal region is defined as $|M(p\pi^{-})-m_{\Lambda}|<6$~MeV/$c^{2}$, where $m_{\Lambda}$ is the nominal $\Lambda$ mass. Throughout this paper, all nominal masses are taken from the PDG~\cite{pdg2026}. 

The $\Xim$ candidates are reconstructed by combining a $\Lambda$ candidate with a $\pim$ in a second vertex fit, again requiring a positive fitted decay length. Each $\Ks$ candidate is reconstructed from two oppositely charged pions constrained to originate from a common vertex; the decay length of the $\Ks$ candidate from the IP must exceed twice its resolution.

If multiple combinations are found in an event, the one with the smallest value of $\Delta_{\rm min}$ is retained, where $\Delta_{\rm min}$ is defined as
\begin{equation}
\begin{split}
\Delta_{\rm min} = \Bigg[ &\left( \frac{M_{p\pi^-} - m_{\Lambda}}{\sigma_{\Lambda}} \right)^{\!2}
+ \left( \frac{M_{\pi^+\pi^-} - m_{K_S^0}}{\sigma_{K_S^0}} \right)^{\!2} \\
&+ \left( \frac{M_{\Lambda\pi^-} - m_{\Xi^-}}{\sigma_{\Xi^-}} \right)^{\!2} \Bigg]^{1/2},
\end{split}
\end{equation}
and $m_{\Lam}$, $m_{\Ks}$, and $m_{\Xim}$ are the nominal masses of the $\Lam$, $\Ks$, and $\Xim$, respectively. The corresponding mass resolutions are obtained by fitting the signal MC distributions with double-Gaussian functions, which yield $\sigma_{\Lam}=2.0$~MeV/$c^{2}$, $\sigma_{K_{S}^0}=4.5$~MeV/$c^{2}$, and $\sigma_{\Xim}=3.0$~MeV/$c^{2}$, respectively.

To suppress backgrounds from
$\psi(3686)\to\pip\pim J/\psi$ and
$\psi(3686)\to K^{*}(892)^{0}\bar{\Sigma}^{+}\Xim$,
vetoes of $\pm3\sigma$ around the nominal $J/\psi$
and $K^{*}(892)^{0}$ masses are applied to
$\mathrm{RM}(\pip\pim)$ and $M(K^{+}\pim)$,
respectively.
For the three $\mathrm{RM}(\pip\pim)$ combinations,
the resolutions obtained from fits are
4.0~MeV/$c^{2}$ for the $\pip\pim$ pair from the
$\Ks$ decay and 3.0~MeV/$c^{2}$ for the combinations
of the $\pip$ from the $\Ks$ decay with the $\pim$
from the $\Lambda$ or $\Xim$ decay.
The fitted resolution of $M(K^{+}\pim)$ is
21.0~MeV/$c^{2}$.

Other potential backgrounds are investigated with the inclusive $\psipn$ MC sample using the event-type analysis tool TopoAna~\cite{topoAna}. No additional peaking background is observed, and the sum of the non-peaking backgrounds is smooth and well described by a polynomial function.

\begin{figure}[htbp]
\centering
\includegraphics[width=1.0\linewidth,trim=0 0 25 0,clip]{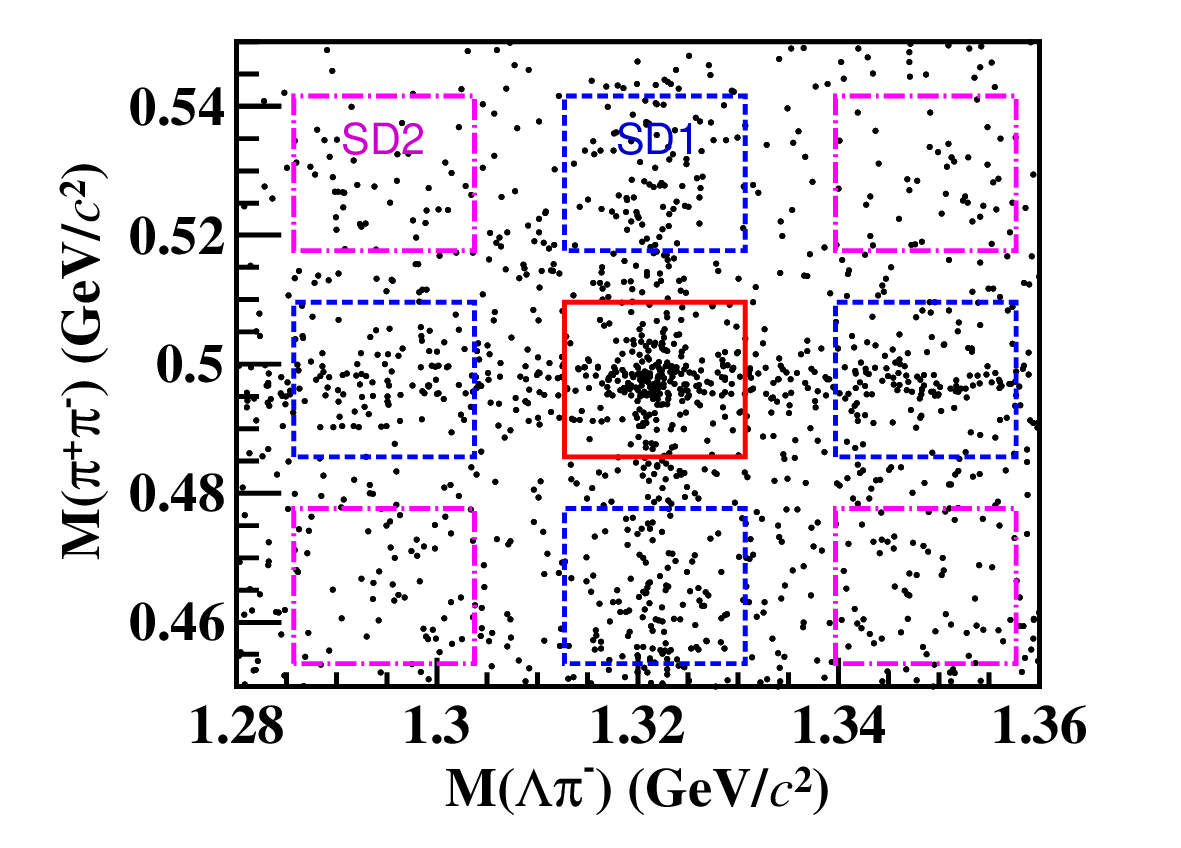}
\caption{Distribution of $M(\pp)$ versus $M(\Lam\pim)$ for data events with $\mathrm{RM}(K^+K_S^0\Xi^-)\in[0.85,1.05]~{\rm GeV}/c^2$. The red solid box marks the signal region, while the blue dashed and pink dot-dashed boxes denote sideband regions SD1 and SD2, respectively.}
\label{scatter}
\end{figure}

\begin{figure*}[htbp]
\begin{minipage}[t]{1\linewidth}
\includegraphics[width=1.0\textwidth]{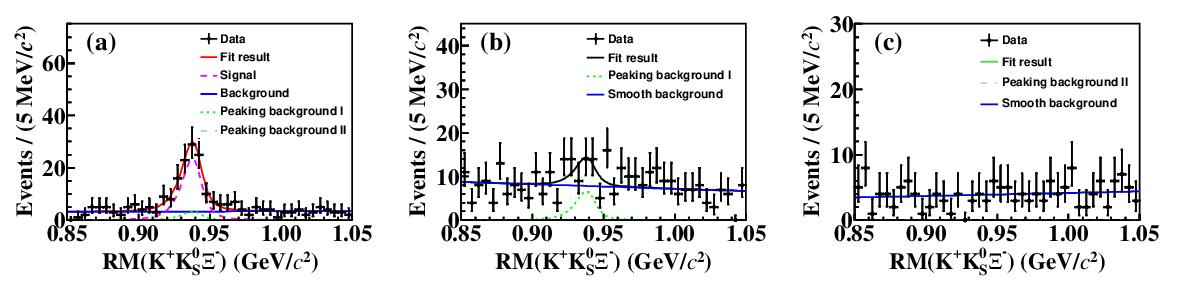}
\end{minipage}		
\caption{Results of the simultaneous fit to the distributions of the recoil mass of the $\Kp\Ks\Xim$ system, $\mathrm{RM}(\Kp\Ks\Xim)$, for selected candidates in the signal region (a), SD1 (b), and SD2 (c). The dots with error bars are data; the red, black, and green solid lines show the total fit results for the signal region, SD1, and SD2, respectively; the pink dashed line denotes the signal shape; and the green and gray dashed lines correspond to the peaking backgrounds in SD1 and SD2, respectively.}
\label{fit_result}
\end{figure*}

Figure~\ref{scatter} shows the distribution of $M(\pp)$ versus $M(\Lam\pim)$ in data for selected events with $\mathrm{RM}(\Kp\Ks\Xim)$ in the range $[0.85,1.05]$~GeV/$c^2$, in which clear clusters of events are visible around the $\Ks$ and $\Xim$ masses. The central box, defined by $|M({\Lambda\pim})-m_{\Xim}|<9$~MeV/$c^{2}$ and $|M({\pip\pim})-m_{\Ks}|<9$~MeV/$c^{2}$, is taken as the signal region (red solid box). The blue dashed boxes indicate sideband region 1 (SD1), in which either the $\Xim$ or the $\Ks$ candidate lies in its signal region while the other lies in its sideband region, i.e., $|M(\Lambda\pi^-) - m_{\Xi^-}| < 9\ \text{MeV}/c^2$ with $|M(\pp)-m_{\Ks}|\in(18,36)\,\rm{MeV}/{\it{c}}^2$, or vice versa. The pink dot-dashed boxes denote sideband region 2 (SD2), in which both candidates lie in their respective sideband regions: $|M(\pp)-m_{\Ks}|\in (18,36)\,\rm{MeV}/{\it{c}}^2$ and $|M(\Lam\pim)-m_{\Xim}|\in(18,36) \,\rm{MeV}/{\it{c}}^2$. After all selection criteria are applied, 245, 336, and 157 candidate events remain in the signal, SD1, and SD2 regions, respectively. Figure~\ref{fit_result} shows the $\mathrm{RM}(K^+\Ks\Xi^-)$ distributions of the selected candidates in the signal, SD1, and SD2 regions. A clear $\bar{n}$ signal is observed in the signal region, while a few peaking-background events are found in SD1.

The continuum background is estimated using data collected at a center-of-mass energy of 3.773~GeV~\cite{cont1, cont2} with the same selection criteria as for the signal channel. The fit gives $N_{\rm con}^{3.773}=27.3\pm8.5$ events; after scaling by the integrated luminosity and the assumed $1/s$ dependence, the expected continuum contribution is $N_{\rm con}=5.5\pm 1.7$ events.

\begin{figure*}[htbp]
\centering
\begin{minipage}[t]{0.32\linewidth}
\includegraphics[width=\textwidth]{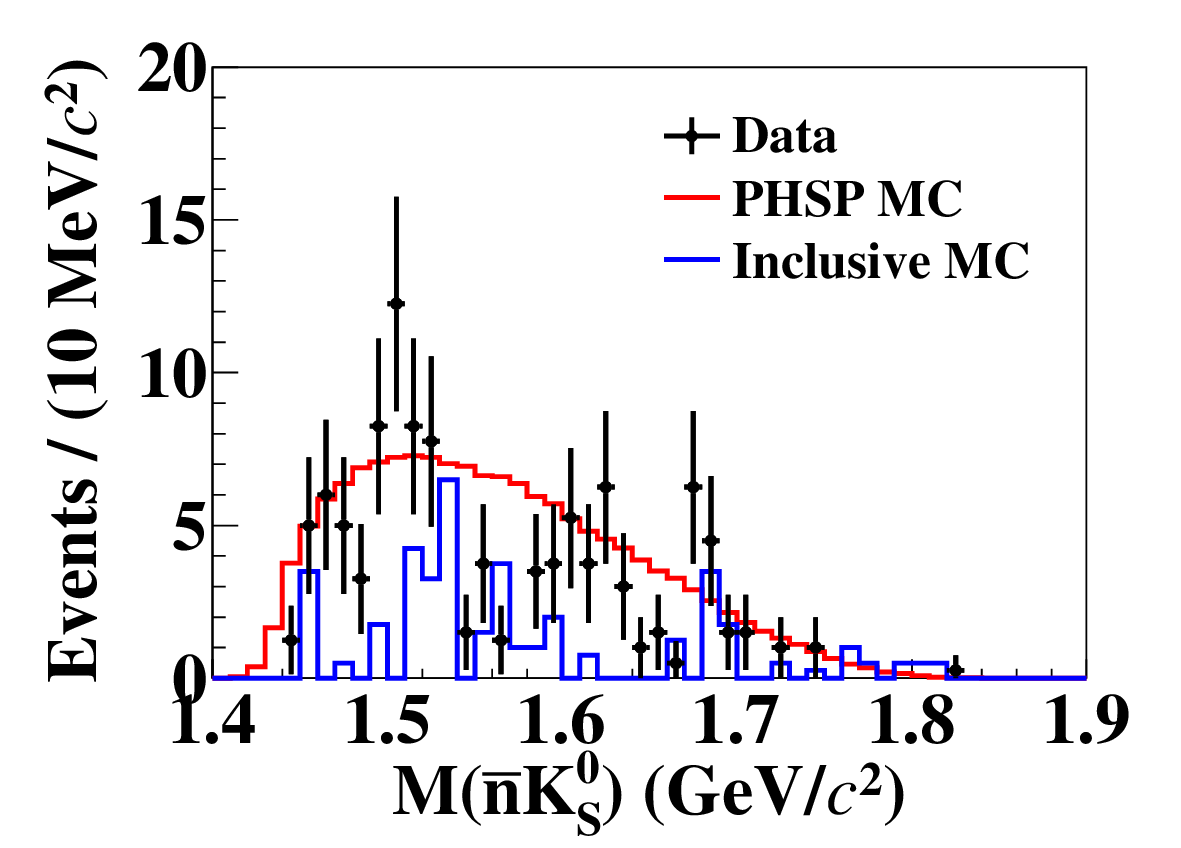}
\end{minipage}
\begin{minipage}[t]{0.32\linewidth}
\includegraphics[width=\textwidth]{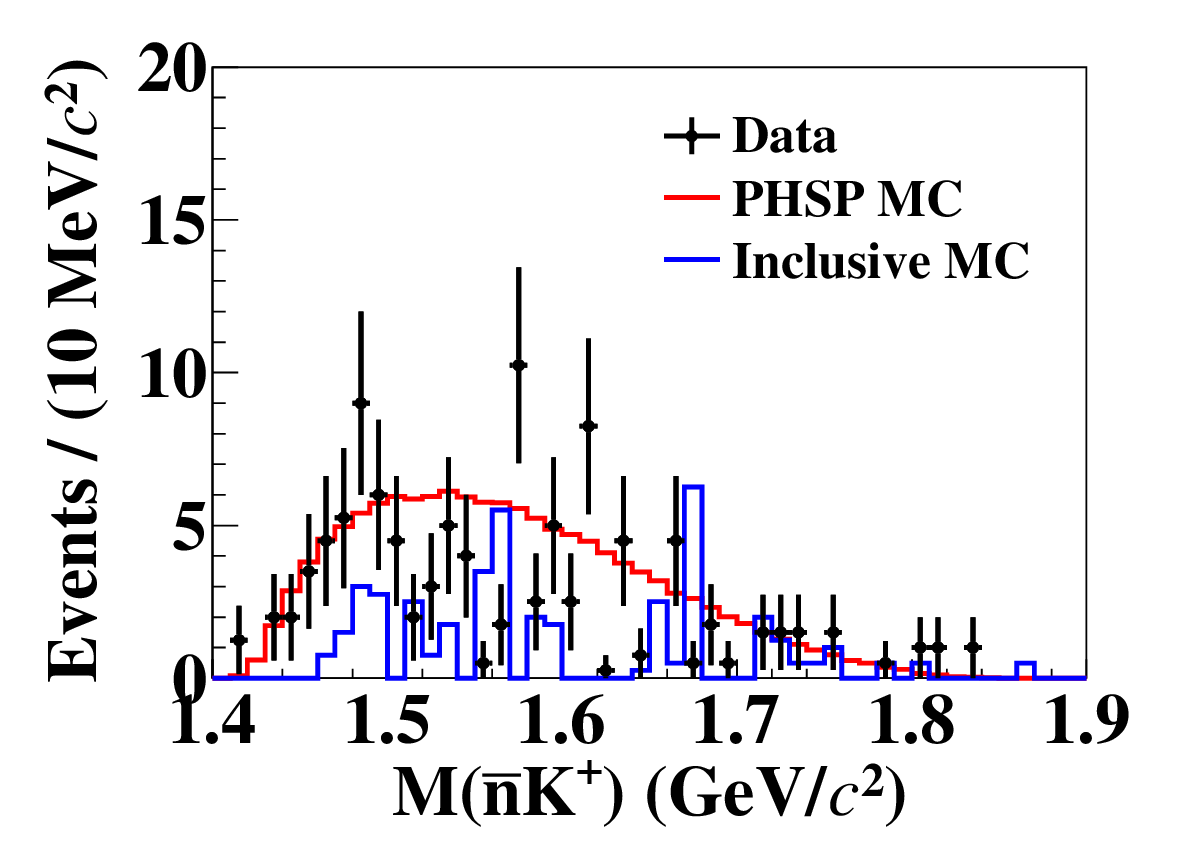}
\end{minipage}
\begin{minipage}[t]{0.32\linewidth}
\includegraphics[width=\textwidth]{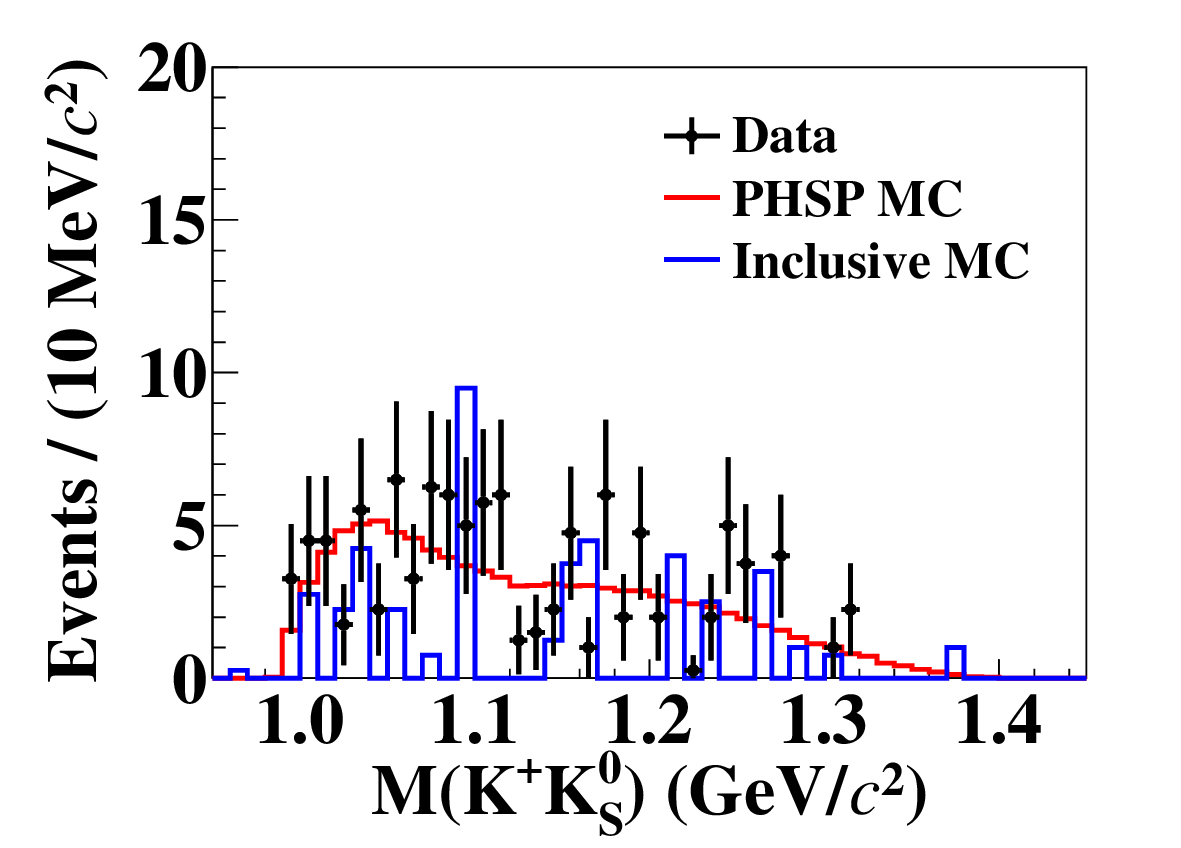}
\end{minipage}
\begin{minipage}[t]{0.32\linewidth}
\includegraphics[width=\textwidth]{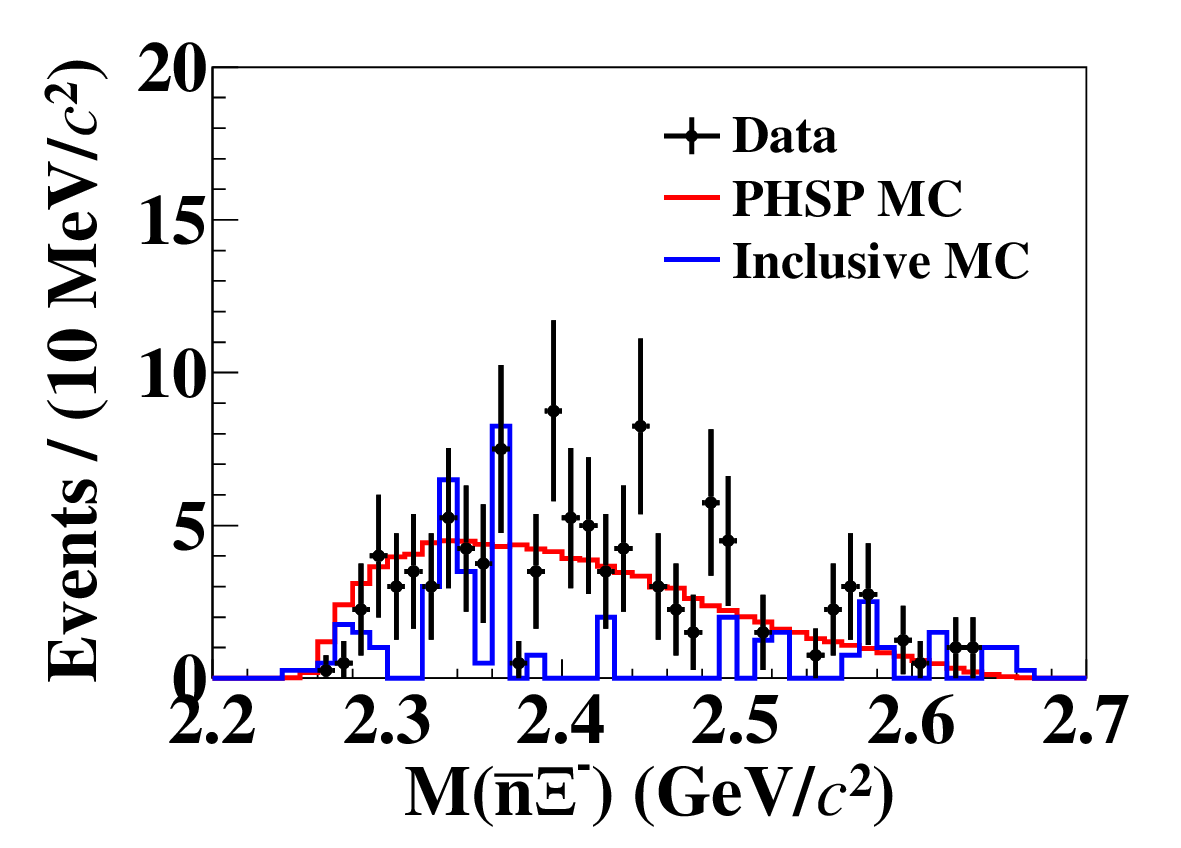}
\end{minipage}
\begin{minipage}[t]{0.32\linewidth}
\includegraphics[width=\textwidth]{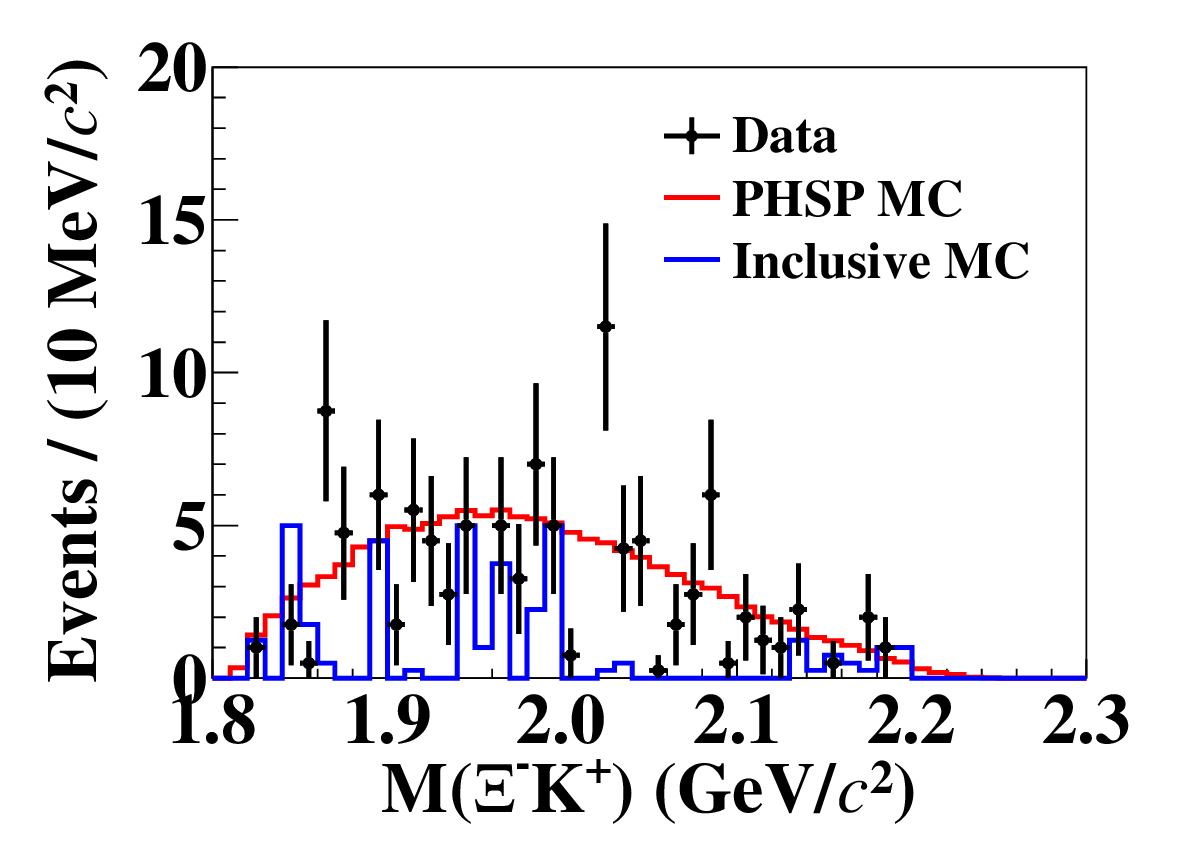}
\end{minipage}
\begin{minipage}[t]{0.32\linewidth}
\includegraphics[width=\textwidth]{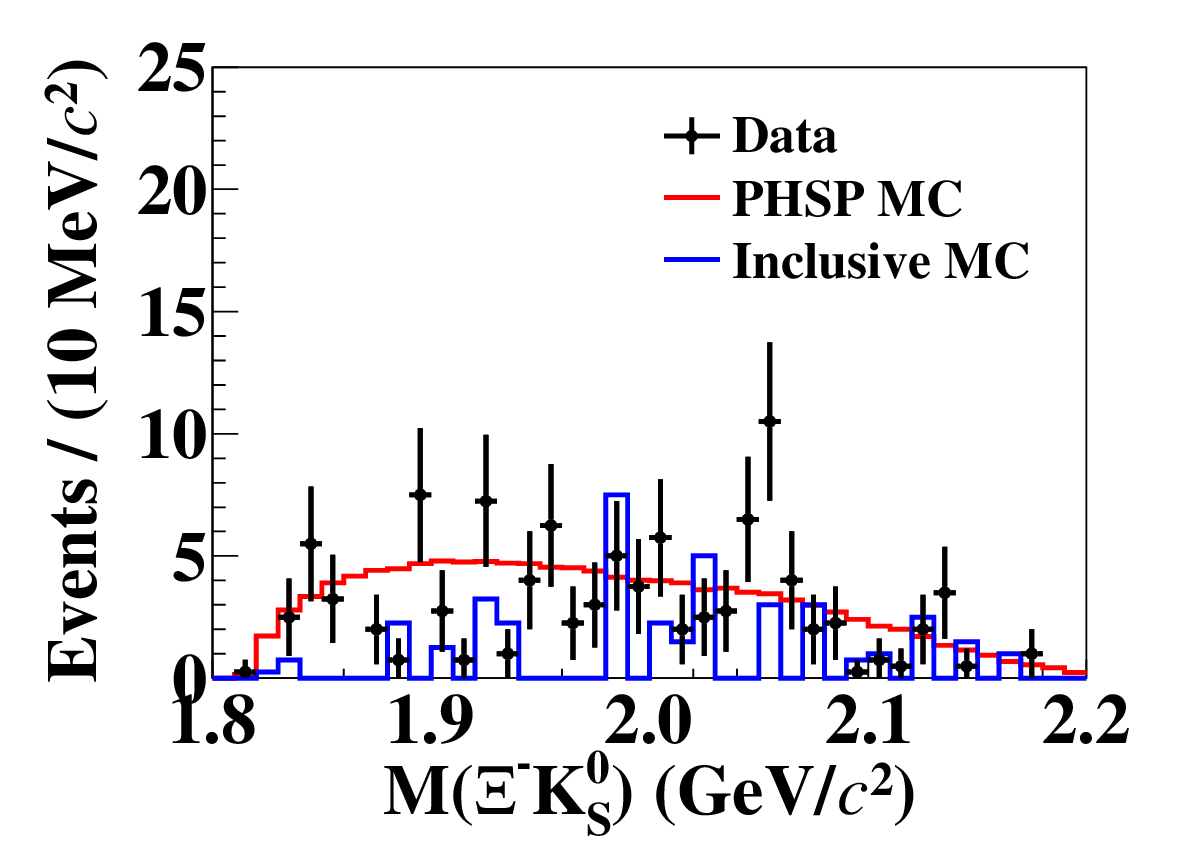}
\end{minipage}
\caption{Invariant-mass distributions of the $\nb\Ks$, $\nb\Kp$, $\Kp\Ks$, $\nb\Xim$, $\Xim\Kp$, and $\Xim\Ks$ pairs. The dots with error bars are data, and the histograms show the PHSP signal MC and inclusive MC samples.}
\label{one_dimension}
\end{figure*}

Possible intermediate states are investigated by examining the invariant-mass spectra of the $\bar{n}K_S^0$, $\bar{n}K^+$, $\Kp\Ks$, $\bar{n}\Xi^-$, $\Xi^{-}\Kp$, and $\Xi^-\Ks$ pairs, shown in Fig.~\ref{one_dimension}. No significant intermediate state is observed, and the PHSP model is therefore used to determine the detection efficiency.

\section{\label{Sec:BR_determined}Signal yield}
As shown in Fig.~\ref{fit_result}, the signal yield is extracted from a simultaneous unbinned maximum-likelihood fit to the $\mathrm{RM}(K^+\Ks\Xi^-)$ distributions in the signal, SD1, and SD2 regions. The signal shape is described by the MC-simulated distribution convolved with a Gaussian function that accounts for the difference in mass resolution between data and MC simulation; the parameters of the Gaussian function are left free and are shared among the three regions. The smooth background is described by a linear function. 

The peaking backgrounds from non-$\Ks/\Xim$ and non-$\Ks\Xim$ events are estimated using the sideband regions (the blue and pink boxes in Fig.~\ref{scatter}). Assuming that these backgrounds are linearly distributed, the number of peaking-background events in the signal region is estimated as
\begin{equation}
N_{\rm bkg}=\frac{1}{2}N1-\frac{1}{4}N2, 
\end{equation}
 where N1 (peaking background I ) and N2 (peaking background II) are the peaking-background yields in SD1 and SD2, respectively, as shown in Fig.~\ref{fit_result} (b) and (c).

After subtracting the peaking background estimated from the sideband regions, the simultaneous fit yields a signal of $N_{\rm sig}=98.1\pm 14.1$ events in the signal region. The BF of $\psipn\to\nb\Kp\Ks\Xim$ is calculated as
\begin{equation}
\Br(\psipn\to\nb\Kp\Ks\Xim)=\frac{N_{\rm sig}-N_{\rm con}}{N_{\psipn}\cdot\Br_{\rm sub}\cdot\varepsilon},
\end{equation}
where $N_{\psipn}$ is the total number of $\psipn$ events, $\Br_{\rm sub}\equiv\Br(\Lam\to p\pim) \cdot \Br(\Ks\to\pp) \cdot \Br(\Xim\too\Lam\pim)$ is the product of the BFs of the intermediate decays, taken from the PDG \cite{pdg2026}, and $\varepsilon$ = ($3.76\pm0.02$)\% is the detection efficiency, whose uncertainty is statistical only. The BF is thus determined to be ($2.05 \pm 0.31$)$\times10^{-6}$, where the uncertainty is statistical only.

The statistical significance of the signal is evaluated from the change in log-likelihood, $\Delta\ln\mathcal{L}$, between the fits with and without the signal component, accounting for the difference of three in the number of degrees of freedom. The significance is found to be $11.9\sigma$ before systematic uncertainties are taken into account.

The fitted yields in the signal, SD1, and SD2 regions, together with the detection efficiency, statistical significance, and BF, are summarized in Table~\ref{bf}.

\begin{table*}[htbp]
\centering
\caption{The fitted signal yield ($N_{\rm sig}$), peaking-background yields in SD1 ($N_{\rm SD1}$) and SD2 ($N_{\rm SD2}$), detection efficiency ($\varepsilon$), statistical significance ($S$), and branching
fraction ($\Br$). The quoted uncertainties are statistical only, and systematic uncertainties are not included in the significance.}
\label{bf}
\setlength{\tabcolsep}{12pt}
\begin{tabular}{ccccccc}
\hline
\hline
Decay mode & \text{$N_{\text{sig}}$} & \text{$N_{\text{SD1}}$} & \text{$N_{\text{SD2}}$} & $\varepsilon$(\%) & S & $\Br(10^{-6})$ \\
\hline
$\psipn\to\nb\Kp\Ks\Xim$ & 98.1 $\pm$ 14.1 & 27.6 $\pm$ 10.4 & 0 $\pm$ 3.9 & $3.76\pm0.02$ & 11.9 & 2.05$\pm$ 0.31 \\
\hline
\hline
\end{tabular}
\end{table*}

\section{Systematic Uncertainties}\label{sec:sysU}
The systematic uncertainties in the BF measurement are summarized in Table~\ref{sum_uncert} and discussed below.

\begin{itemize}
                                               
\item[(I)]{{\bf $\Kp$ tracking and PID:}}
The uncertainties associated with the tracking and PID efficiencies of the $\Kp$ candidate are estimated with the control sample $\psipn\too\pp\jpsi$ with $\jpsi\too2(\Kp\Km)$~\cite{Kaon:uncertainty}. The differences between data and MC simulation in the tracking and PID efficiencies, 0.6\% and 0.3\%, respectively, are taken as the corresponding systematic uncertainties. The tracking and PID uncertainties for the remaining charged
particles are included in the $\Xi^{-}$ and $K_{S}^{0}$ reconstruction uncertainties discussed below.

\item[(II)]{\bf $\Xi^-$ reconstruction:} The systematic uncertainty associated with $\Xi^{-}$ reconstruction is 6.6\%, taken from Ref.~\cite{psi_xixi}, where it was determined using a $J/\psi\to\Xi^{-}\bar{\Xi}^{+}$ control sample. It accounts for data--MC efficiency differences in tracking and PID for the charged particles in the $\Xi^{-}$ decay chain, as well as in $\Lambda$ and $\Xi^{-}$ reconstruction.

\item[(III)]{\bf $\Ks$ reconstruction and pion PID:}
The uncertainty associated with $\Ks$ reconstruction is estimated with the control sample $\jpsi\to\Kstarpm K^{\mp}$~\cite{Kaon:uncertainty}. The efficiency difference between data and MC simulation, 2.0\%, is taken as the systematic uncertainty, which includes contributions from the $\pi^{\pm}$ tracking efficiency, the $\Ks$ mass-window requirement, and the vertex and secondary-vertex fits. The pion PID efficiency is studied with the control sample $\jpsi\to\pip\pim\pi^{0}$~\cite{pionpid}; the difference between data and MC simulation is within 1.0\% per pion, and a 2.0\% systematic uncertainty is assigned.

\item[(IV)]{\bf $\jpsi$-related background veto:} 

The uncertainty associated with the $\jpsi$ veto is estimated with the control sample $\psi(3686)\too\pi^+\pi^-J/\psi\too\pi^+\pi^- p\bar{p}$. The differences between data and MC simulation obtained from the control sample are propagated to the signal MC sample, and the resulting difference in the $\jpsi$ veto efficiency is found to be negligible.

\item[(V)]{\bf $\Kstar$-related background veto:} 
The uncertainty associated with the $\Kstar$ veto is estimated with the control sample $J/\psi \too K^{*0}K_S^0\too K^+\pim\pip\pim$. The differences between data and MC simulation obtained from the control sample are propagated to the signal MC sample, and the resulting change in the $\Kstar$ veto efficiency, 0.6\%, is taken as the systematic uncertainty.

\item[(VI)]{\bf MC statistics:}
The relative statistical uncertainty of the detection efficiency arising from the finite size of the signal MC sample, 0.5\%, is taken as the systematic uncertainty.

\item[(VII)]{\bf  Fit method:}
\item{\bf  Fit range:}
To estimate the systematic uncertainty associated with the fit range, the fit range is varied ten times in steps of 4~MeV/$c^2$. For each variation, the deviation between the alternative and nominal results is quantified by $\zeta=\frac{\left|\Br_{\text {nominal }}-\Br_{\text {test}}\right|}{\sqrt{\left|\sigma_{\Br\text{,nominal }}^2-\sigma_{\Br\text {,test}}^2\right|}}$, where $\Br$ denotes the measured BF of $\psipn\too \nb\Kp\Ks\Xim$ and $\sigma$ its statistical uncertainty. If $\zeta$ is less than 2.0, the associated systematic uncertainty is considered negligible according to the Barlow test~\cite{barlow_test}; otherwise, the relative difference is taken as the systematic uncertainty.

\item{\bf Signal shape:}
The uncertainty associated with the signal shape is evaluated by repeating the fit with the MC-simulated signal shape without the Gaussian convolution used in the nominal fit. The resulting difference in the BF, 0.4\%, is taken as the systematic uncertainty.

\item{\bf Background shape:}
The uncertainty associated with the background shape is estimated by replacing the first-order polynomial with a second-order polynomial. The resulting difference in the BF, 3.3\%, is taken as the systematic uncertainty.

\item[(VIII)]{\bf Sideband range:}
To estimate the systematic uncertainty associated with the two-dimensional sideband method, the sideband boundaries are varied: the nominal sideband interval $(18,36)~{\rm MeV}/c^2$ is replaced by the alternative intervals $(a,a+18)~{\rm MeV}/c^2$ with $a=16,\ 17, \ 19,\ 20~{\rm MeV}/c^2$. Each variation is evaluated with the Barlow test~\cite{barlow_test} as described above, and the relative difference corresponding to the largest $\zeta$ value, 2.6\%, is assigned as the systematic uncertainty.

\item[(IX)]{\bf  Intermediate-state BFs:}
The uncertainties of the BFs of the intermediate decays $\Ks\to\pip\pim$, $\Xim\to\Lam\pim$, and $\Lam\to p\pim$ are taken from the PDG~\cite{pdg2026}, with relative uncertainties of 0.08\%, 0.04\%, and 0.78\%, respectively.

\item[(X)]{\bf \boldmath$N_{\psi(3686)}$:}
The uncertainty in the total number of $\psi(3686)$ events, determined using inclusive hadronic $\psi(3686)$ decays, is 0.5\%~\cite{psip_events}.

\item[{(XI)}]{\bf Possible interference between resonance and continuum production:}
The uncertainty due to possible interference between the resonance and continuum amplitudes is evaluated following Ref.~\cite{intf}. The cross section for a specific exclusive final state $f$ can be written as
\begin{equation}
\sigma_{\rm total}^{f}(s)=\left|a_{c}^{f}(s)+e^{i\phi}a_{R}^{f}(s)\right|^{2}.
\end{equation}
Here, $a_{c}^{f}(s)$ and $a_{R}^{f}(s)$ are the continuum and resonant amplitudes, respectively, and $\phi$ is their relative phase. The impact of the interference relative to the resonance term is defined as
\begin{equation}
r_{R}^{f}=\frac{2}{\hbar c}AB\sin\phi,\qquad A=\sqrt{\frac{\sigma_{c}^{f}(s)}{\Br^{f}}}.
\end{equation}
Here, $\hbar c$ is the conversion constant, $\sigma_{c}^{f}(s)$ is the continuum cross section, $\Br^{f}$ is the BF measured in this analysis, and $B$ is a constant determined from the resonance parameters following Ref.~\cite{intf}. The continuum cross section at the $\psi(3686)$ energy, extrapolated from the $\sqrt{s}=3.773$~GeV data, is
\begin{equation}
\sigma_{c}^{f}(s)=\frac{N_{c}}{\mathcal{L}_{3.773}\varepsilon_{3.773}}\frac{(3.773)^{2}}{(3.686)^{2}}.
\end{equation}
Here, $N_{c}=27.3\pm8.5$, $\mathcal{L}_{3.773}=20274.8$~pb$^{-1}$, and $\varepsilon_{3.773}=4.68\%$. Owing to the limited amount of off-resonance data, the relative phase cannot be determined. Assuming a uniform prior for the interference contribution~\cite{NISTUniform}, the corresponding relative uncertainty is
\begin{equation}
\delta_{\rm intf}=\frac{r_{R}^{f}(90^\circ)-r_{R}^{f}(-90^\circ)}
{\sqrt{12}}=4.8\%.
\end{equation}
This value is assigned as the systematic uncertainty associated with the possible interference.

\end{itemize}
All systematic uncertainties are summarized in Table~\ref{sum_uncert}; the total uncertainty is obtained by adding the individual contributions in quadrature, assuming they are independent.

\begin{table}[H]
\caption{Relative systematic uncertainties in the measurement of the BF of $\psipn\to\nb\Kp\Ks\Xim$.}
\centering
\label{sum_uncert}
\begin{tabular}{lc}
\hline
\hline
Source & Uncertainty (\%) \\
\hline
$\Kp$ Tracking                      & 0.6     \\
$\Kp$ PID                           & 0.3     \\
$\Xi^-$ reconstruction              & 6.6     \\
$\Ks$ reconstruction                & 2.0     \\
$\Ks$ daughter-pion PID             & 2.0     \\
$\jpsi$-related background veto  & negligible     \\
$\Kstar$-related background veto & 0.6     \\
MC statistics & 0.5 \\
Fit range                           & 1.9     \\
Signal shape                        & 0.4      \\
Background shape                    & 3.3      \\
Sideband range                      & 2.6     \\
Intermediate-state BFs                          & 0.8     \\
$N_{\psipn}$                        & 0.5     \\
Interference                        & 4.8     \\
\hline
Total                               & 9.9     \\
\hline\hline
\end{tabular}
\end{table}

Including the systematic uncertainties, the signal significance is determined to be $10.3\sigma$. For comparison with the charge-symmetry-related mode $\psipn\too p\Km\Ks\bar{\Xi}^{0}$, the ratio
\begin{equation}
R_{\rm iso}=
\frac{\mathcal{B}(\psipn\too\nb\Kp\Ks\Xim)}{\mathcal{B}(\psipn\too p\Km\Ks\bar{\Xi}^{0})},
\end{equation}
is determined to be $R_{\rm iso}=0.72\pm0.18$, where the uncertainty includes both statistical and systematic contributions. The expected value of this ratio follows from considering the neutral-kaon flavor at the strong-production vertex. The decay measured in this work corresponds to the underlying flavor configuration $\nb\Kp K^{0}\Xim$. In the isospin limit, the charge-symmetry transformation $U_{C}=\exp(i\pi I_{2})$ maps this state onto $\pb K^{0}\Kp\Xi^0$, up to conventional phase factors; the latter corresponds to the charge-conjugate of the comparison mode. Since the initial $\psipn$ state has isospin $I=0$ and the strong interaction is invariant under charge symmetry, the phase-space-integrated partial widths of the two charge-symmetry-related processes are equal in the isospin limit. The common projection of the neutral-kaon flavor state onto the experimentally reconstructed $\Ks$ state cancels in the ratio. Therefore, $R_{\rm iso}=1$ is expected in the isospin limit. This relation holds for the full decay amplitude, independent of the intermediate-resonance composition. The measured value is consistent with this expectation within the uncertainties.

\section{Summary}
In summary, using $(2712.4\pm 14.3)\times10^6\ \psipn$ events collected with the BESIII detector, we have observed the decay $\psipn\to\nb\Kp\Ks\Xim$ for the first time with a significance of $10.3\sigma$, including systematic uncertainties. The corresponding BF is measured to be $\Br(\psipn\to\nb\Kp\Ks\Xim)=
(2.05\pm0.31_{\text{stat}}\pm0.20_{\text{syst}})\times10^{-6}$, where the first uncertainty is statistical and the second systematic. As a check of isospin consistency, the measured BF is compared with that of the charge-symmetry-related mode $\psipn\to pK^-\Ks\bar{\Xi}^{0}$~\cite{BAM969}, yielding the ratio $R_{\rm iso}=0.72\pm0.18$, which is consistent with the expectation $R_{\rm iso}=1$ in the isospin limit. With the current sample size, no clear evidence for intermediate resonant structures is observed in the $\psipn\to\nb\Kp\Ks\Xim$ decay; a larger $\psi(3686)$ data sample would allow a more detailed study of the decay dynamics.

\section{ACKNOWLEDGMENTS}
The BESIII Collaboration thanks the staff of BEPCII (https://cstr.cn/31109.02.BEPC) and the IHEP computing center for their strong support. This work is supported in part by National Key R\&D Program of China under Contracts Nos. 2023YFA1606000, 2023YFA1606704, 2025YFA1613900; National Natural Science Foundation of China (NSFC) under Contracts Nos. 12475197, 12275067, 11635010, 11935015, 11935016, 11935018, 12025502, 12035009, 12035013, 12061131003, 12192260, 12192261, 12192262, 12192263, 12192264, 12192265, 12221005, 12225509, 12235017, 12342502, 12361141819, 12535005; the Chinese Academy of Sciences (CAS) Large-Scale Scientific Facility Program; the Strategic Priority Research Program of Chinese Academy of Sciences under Contract No. XDA0480600; CAS under Contract No. YSBR-101; 100 Talents Program of CAS; The Institute of Nuclear and Particle Physics (INPAC) and Shanghai Key Laboratory for Particle Physics and Cosmology; Agencia Nacional de Investigaci\'on y Desarrollo de Chile (ANID), Chile under Contract No. ANID CCTVal CIA250027; Istituto Nazionale di Fisica Nucleare, Italy; Knut and Alice Wallenberg Foundation under Contracts Nos. 2021.0174, 2021.0299, 2023.0315; Ministry of Development of Turkey under Contract No. DPT2006K-120470; National Research Foundation of Korea under Contract No. RS-2026-25486791; Natural Science Foundation of Henan Province under Contract No. 262300421060; Science and Technology R\&D Program Joint Fund Project of Henan Province under Contract No. 225200810030; Science and Technology Innovation Leading Talent Support Program of Henan Province under Contract No. 254200510039; Henan Province Foreign Scientists Studio under Contract No. GZS2020032; National Science and Technology fund of Mongolia; Polish National Science Centre under Contracts Nos. 2024/53/B/ST2/00975, 2025/58/E/ST2/00051; STFC (United Kingdom); Swedish Research Council under Contract No. 2019.04595; U. S. Department of Energy under Contract No. DE-FG02-05ER41374.

\end{document}